\documentclass[12pt]{iopart}

\usepackage{lipsum}
\usepackage{graphicx,subfigure,float,graphics,amssymb,url}
\usepackage{epsfig}
\begin{document}

\title[]{Shape evolution of the lowest collective states in the $^{94-104}$Zr even-even isotopic chain}

\author{R. Benjedi$^{1}$ and P. Buganu$^{2}$}
\address{$^{1}$High Energy Physics, Astrophysics and Geosciences Laboratory, Department of Physics, Faculty of Science Semlalia, Cadi Ayyad University, P. O. B. 2390, Marrakesh 40000, Morocco}
\address{$^{2}$"Horia Hulubei"$-$National Institute for R\&D in Physics and Nuclear Engineering, Str. Reactorului 30, RO-077125, POB-MG6 Bucharest-M\v{a}gurele, Romania}
\ead{buganu@theory.nipne.ro}
\vspace{10pt}

\begin{abstract}
The $^{94-104}$Zr even-even isotopes are investigated using the Bohr-Mottelson Hamiltonian with octic potential and axially-symmetric deformation in relation to the change in shape of their lowest states, as well as for the presence of the shape coexistence and mixing. A ground-state phase transition, from an approximately spherical shape to an axially-symmetric one, is observed having the critical point in $^{100}$Zr for which the ground state presents a mixing of the two shapes. On the other hand, the change in shape for the lowest excited states takes place even earlier starting with $^{96}$Zr, resulting that the overall shape transition within this isotopic chain is not so abrupt. This latter behavior explains very well the evolution of the $B(E2;2_1^+\rightarrow0_1^+)$ transition along the isotopic chain. This quantity has a minimum value for $^{96}$Zr, where the $2_1^+$ state is already axially-symmetric deformed compared to the $0_1^+$ state which still remains approximately spherical. From this point, the $B(E2;2_1^+\rightarrow0_1^+)$ transition increases slowly once the deformed minimum of the potential drops lower than the spherical one, respectively more rapidly when the critical point is crossed and the difference in the $\beta_2$ deformation of the two states decreases with the increase of the atomic mass $A$. The shape coexistence and mixing phenomena are present in the new investigated $^{98,100,102}$Zr isotopes, being evidenced in relation to their structure of the states, while the $^{104}$Zr shows clear features corresponding to a $\gamma$-stable axially-symmetric rotor.
\end{abstract}

%
\vspace{2pc}

\section{Introduction}
A part of the nuclei can describe a phase transition with respect to their shape in the ground state \cite{Casten,Cejnar}, including a crossing of a critical point \cite{Iachello1,Iachello2}. The excited collective states of these nuclei, more or less, preserve the ground state deformation being mainly associated with pure rotations or rotation-vibrations around the equilibrium shape. A deviation from this picture was advanced many years ago \cite{Morinaga,Federman,Gerace} and encountered often over the time, being given by the presence of the shape coexistence and mixing phenomena \cite{Heyde1,Wood1,Heyde2}. In this situation, the lowest excited states of the nucleus can have distinct shapes than that of the ground state which affects the pattern of the level structure, as well as the strength of the quadrupole and monopole electromagnetic transitions between these states, leading in this way to specific signatures for these phenomena \cite{Bonatsos1,Garrett,Bonatsos2}. Therefore, these signatures further allowed a localization of this type of nuclei on the nuclear chart in the form of islands of shape coexistence \cite{Martinou1,Martinou2}. Recently, it has been observed that another special category of nuclei, manifesting the so-called $B_{4/2}$ anomaly \cite{Cakirli}, can be related the presence of the shape coexistence. These nuclei are localized in the vicinity of these islands having an enhanced triaxial deformation \cite{Pascu1,Pascu2}. The triaxiality was previously taken in consideration as a possible factor for the $B_{4/2}$ anomaly \cite{Zhang,Teng}, while recently the shape coexistence and mixing has been added \cite{Buganu2,Buganu3}. A special case is represented by the $^{94}$Zr nucleus, for which it has been found that a coexistence between an approximately spherical shape and an axially-symmetric deformed one is behind the $B_{4/2}$ anomaly, while the triaxial deformation is only indirectly involved \cite{Buganu2}.
Therefore, investigating the shape evolution along a nuclear chain implies a special attention to both the properties of the ground state and those of the excited states since many phenomena are involved in the structure of the states, a part of them being mentioned above. This is also the case of the current approach applied to investigate the shape evolution within the $^{94-104}$Zr even-even isotopes known in literature for the presence of these phenomena \cite{Marchini,Zielinska,Petrovici,Garcia,Togashi,Witt}. A special attention is given here to the rapid change in shape reported in the vicinity of the $^{100}$Zr isotope \cite{Garcia,Togashi,Kumar,Gavrielov}, respectively to the structure of the states of these isotopes in relation to the presence of the shape coexistence and mixing phenomena. The model involved in the present study is based on the Bohr-Mottelson Hamiltonian \cite{Bohr} numerically solved for an octic potential and axially-symmetric deformation \cite{Buganu1}. The $^{94}$Zr isotope has been recently investigated using a sextic potential, finding a triple shape coexistence and reproducing the $B_{4/2}$ anomaly \cite{Buganu2}. Instead, an octic potential without the sixth therm has been applied for the $^{96}$Zr isotope leading to a presence of a shape coexistence for its lowest states \cite{BudacaR}. Nevertheless, these two isotopes are included in the present study in order to have an overall image related to the change in shape along the isotopic chain. Concerning the $^{98,100,102,104}$Zr isotopes, the structure of their lowest collective states are for the first time considered within the present model.

The plan of the work is the following. The Bohr-Mottelson Hamiltonian with octic potential and axially-symmetric deformation is introduced in Section 2, while its applications to the lowest collective states of the $^{94-104}$Zr isotopic chain are presented and discussed in Section 3 in relation to the corresponding experimental data and previous studies dedicated to these isotopes. Finally, the main achievements of the present study are highlighted in Section 4.

\section{Description of the model}
The model involved in the present study is based on the Bohr-Mottelson Hamiltonian \cite{Bohr}, written here in the intrinsic reference frame:
\begin{eqnarray}
\hat{H}&=&-\frac{\hbar^{2}}{2B}\left[\frac{1}{\beta^{4}}\frac{\partial}{\partial\beta}\beta^{4}\frac{\partial}{\partial\beta}+\frac{1}{\beta^{2}\sin3\gamma}\frac{\partial}{\partial\gamma}\sin3\gamma\frac{\partial}{\partial\gamma}\right]\nonumber\\
&&+\frac{\hbar^{2}}{8B\beta^{2}}\sum_{k=1}^{3}\frac{\hat{L}_{k}^{2}}{\sin^{2}\left(\gamma-\frac{2\pi}{3}k\right)}+V(\beta,\gamma).
\label{Hamiltonian}
\end{eqnarray}
Eq. (\ref{Hamiltonian}) contains two kinetic terms in the deformation coordinates $\beta$ and $\gamma$, a rotational term depending also on the angular momentum projections $\hat{L}_k$ and implicitly on the three Euler angles $(\theta_1,\theta_2,\theta_3)$, respectively a potential energy $V(\beta,\gamma)$. The scaling factor of the Hamiltonian depends on the Planck's constant $\hbar$ and on the mass parameter $B$. Therefore, one has a five-dimensional eigenvalue problem:
\begin{equation}
\hat{H}\Psi(\beta,\gamma,\theta_1,\theta_2,\theta_3)=E\Psi(\beta,\gamma,\theta_1,\theta_2,\theta_3),
\end{equation}
where $E$ is the total energy of the nuclear system. A first step in solving this equation is to consider separable forms for both wave function and potential energy \cite{Bohr,Wilets}:
\begin{equation}
\Psi(\beta,\gamma,\theta_1,\theta_2,\theta_3)=F(\beta)\psi(\gamma,\theta_1,\theta_2,\theta_3),\;\; V(\beta,\gamma)=V_{1}(\beta)+\frac{1}{\beta^{2}}V_{2}(\gamma),
\label{potential}
\end{equation}
which leads to an exact separation of the variable $\beta$ from the other four:
\begin{equation}
\left[-\frac{1}{\beta^{4}}\frac{\partial}{\partial\beta}\beta^{4}\frac{\partial}{\partial\beta}+v_{1}(\beta)-\varepsilon+\frac{\Lambda}{\beta^{2}}\right]F(\beta)=0,
\label{eqbeta}
\end{equation}
\begin{eqnarray}
&&\left[-\frac{1}{\sin3\gamma}\frac{\partial}{\partial\gamma}\sin3\gamma\frac{\partial}{\partial\gamma}+\frac{1}{4}\sum_{k=1}^{3}\frac{\hat{L}_{k}^{2}}{\sin^{2}\left(\gamma-\frac{2\pi}{3}k\right)}+v_{2}(\gamma)\right]\psi(\gamma,\theta_1,\theta_2,\theta_3)\nonumber\\
&&=\Lambda\psi(\gamma,\theta_1,\theta_2,\theta_3).
\label{eqgamma}
\end{eqnarray}
The following notations $\varepsilon=\frac{2B}{\hbar^{2}}E$, $v_{1}(\beta)=\frac{2B}{\hbar^{2}}V_{1}(\beta)$ and $v_{2}(\gamma)=\frac{2B}{\hbar^{2}}V_{2}(\gamma)$ are adopted in order to simplify the equations (\ref{eqbeta}) and (\ref{eqgamma}), while by $\Lambda$ is denoted the constant of separation. Further, Eq. (\ref{eqgamma}) is solved as in \cite{Budaca1,Budaca2} considering a potential in $\gamma$ with a prolate minimum and an expression which allows a decoupling of the ground and $\beta$ bands from the $\gamma$ band:
\begin{equation}
v_{2}(\gamma)=2q^{2}(1-\cos3\gamma)+d,
\end{equation}
where $q$ and $d$ are free parameters. Additionally, the rotational term is expanded in power series around the minimum $\gamma_{0}=0^0$ of the $\gamma$ potential keeping only the zero order approximation \cite{Iachello1,Davydov}:
\begin{equation}
\frac{1}{4}\sum_{k=1}^{3}\frac{\hat{L}_{k}^{2}}{\sin^{2}\left(\gamma-\frac{2\pi}{3}k\right)}\approx\frac{\hat{L}^{2}}{3}+\hat{L}_{3}^{2}\left(\frac{1}{4\sin^{2}\gamma}-\frac{1}{3}\right).
\label{opomega}
\end{equation}
Introducing the operator (\ref{opomega}) in Eq. (\ref{eqgamma}) and considering $\psi(\gamma,\theta_1,\theta_2,\theta_3)=\eta(\gamma)D_{M,K}^{(L)}(\theta_{1},\theta_{2},\theta_{3})$, where $D(\theta_{1},\theta_{2},\theta_{3})$ is the Wigner function \cite{Wigner}, one obtains an equation depending only on the $\gamma$ variable \cite{Iachello1}:
\begin{equation}
\left[-\frac{1}{\gamma}\frac{\partial}{\partial\gamma}\gamma\frac{\partial}{\partial\gamma}+\frac{K^{2}}{4\gamma^{2}}+(3q)^{2}\gamma^{2}\right]\eta(\gamma)=\epsilon_{\gamma}\eta(\gamma),
\label{eqgos}
\end{equation}
where \cite{Budaca2},
\begin{equation}
\epsilon_{\gamma}=6q(n_{\gamma}+1)=\Lambda-\frac{L(L+1)-K^{2}}{3}-d.
\end{equation}
Here, $L(L+1)$ is the eigenvalue of the total angular momentum $\hat{L}$, while $M$ and $K$ correspond to the total angular momentum projections on the third axis in the laboratory and intrinsic reference frames, respectively $n_{\gamma}$ is the quantum number associated with the $\gamma$ vibrations:
\begin{equation}
n_{\gamma}=2n+\frac{|K|}{2},\;n=0,1,2,...
\end{equation}
Further, by considering $d=-6q$ as in \cite{Budaca2}, one gets the expression for the separation constant $\Lambda$:
\begin{equation}
\Lambda=\frac{L(L+1)-K^2}{3}+6qn_{\gamma}.
\label{ompro}
\end{equation}
For the ground and $\beta$ bands $K=0$ and $n_{\gamma}=0$, while for the first $\gamma$ band $K=2$ and $n_{\gamma}=1$. Therefore, the free parameter $q$ contributes only to the $\gamma$ band description. Concerning the functions $\eta(\gamma)$, these are expressed in terms of the Laguerre polynomials as in \cite{Iachello1}. Having now determined the separation constant, one can go back to Eq. (\ref{eqbeta}) which has been numerically solved  for an octic potential \cite{Budaca3,Buganu1}:
\begin{equation}
v_{1}(\beta)=\beta^{2}+b_{1}\beta^{4}+b_{2}\beta^{6}+b_{3}\beta^{8},
\label{OP}
\end{equation}
where $b_{1}$, $b_{2}$ and $b_{3}$  are free parameters. The polynomial potential is scaled so that the parameter of the $\beta^{2}$ term to be set to unity \cite{Budaca1}. The basis for diagonalization is constructed using the solutions of the infinite square well potential (ISWP), which in turn depend on the Bessel functions of the first kind $J_{n,\nu}$ of index $\nu$ \cite{Iachello1}:
\begin{equation}
f_{n,\nu}(\beta)=\frac{\sqrt{2}}{\beta_{w}}\frac{\beta^{-\frac{3}{2}}J_{n,\nu}\left(\frac{z_{n,\nu}}{\beta_{w}}\beta\right)}{J_{\nu+1}(z_{n,\nu})}.
\end{equation}
Here, $\beta_{w}$ defines the ISWP, while $z_{n,\nu}$ is the nth zero of the Bessel function. Thus, the function of the octic potential is expanded in this basis as \cite{Budaca3,Buganu1,Taseli}:
\begin{equation}
F_{\xi,\nu}(\beta)=\sum_{n=1}^{n_{Max}}A_{\xi n}f_{n,\nu}(\beta),
\label{totwav}
\end{equation}
where $A_{\xi n}$ are the eigenvector components indexed by $\xi=n_{\beta}+1$, with $n_{\beta}=0,1,2,...$ being the quantum number associated to the $\beta$ vibration motion. In turn, $n_{Max}$ is related to the dimension of the basis. With these functions, the general matrix element corresponding to Eq. (\ref{eqbeta}) with octic potential becomes:
\begin{equation}
H_{mn}=\left(\frac{z_{n,\nu}}{\beta_{w}}\right)^{2}\delta_{mn}+\beta_{w}^{2}I_{mn}^{(\nu,1)}+\sum_{i=2}^{4}b_{i-1}\beta_{w}^{2i}I_{mn}^{(\nu,i)},
\label{matrixelements}
\end{equation}
with
\begin{equation}
I_{mn}^{(\nu,i)}=\frac{2}{J_{\nu+1}(z_{m,\nu})J_{\nu+1}(z_{n,\nu})}\int_{0}^{1}J_{\nu}(z_{m,\nu}x)J_{\nu}(z_{n,\nu}x)x^{2i+1}dx,
\end{equation}
being the integrals for the octic potential terms. These integrals are parameter free due to the change of variable $x=\beta/\beta_{w}$. This property simplify the numerical calculations. Further, having the matrix elements, the energies can be calculated as a function of the free parameters and of the quantum numbers
\begin{equation}
E_{\xi,n_{\gamma},L,K}=\frac{\hbar^{2}}{2B}\varepsilon_{\xi,n_{\gamma},L,K}(b_{1},b_{2},b_{3},q).
\label{energy}
\end{equation}
Alternatively, a normalized form of the energy can be used to remove the scaling parameter:
\begin{equation}
R_{\xi,n_{\gamma},L,K}=\frac{E_{\xi,n_{\gamma},L,K}-E_{1,0,0,0}}{E_{1,0,2,0}-E_{1,0,0,0}}.
\label{norpro}
\end{equation}
The total wave function, including all five variables, is finally written as:
\begin{equation}
\Psi_{\xi,n_{\gamma},L,K}(\beta,\gamma,\theta_{1},\theta_{2},\theta_{3})=F_{\xi,\nu}(\beta)\eta_{n_{\gamma},L,K}(\gamma)\Theta_{L,M,K}(\theta_{1},\theta_{2},\theta_{3}),
\end{equation}
where,
\begin{eqnarray}
\Theta_{L,M,K}(\theta_{1},\theta_{3},\theta_{3})&=&\sqrt{\frac{2L+1}{16\pi^{2}(1+\delta_{K,0})}}\times\nonumber\\
&&\left[D_{M,K}^{(L)}(\theta_{1},\theta_{3},\theta_{3})+(-1)^{L}D_{M,-K}^{(L)}(\theta_{1},\theta_{3},\theta_{3})\right].
\label{wavet}
\end{eqnarray}
Besides energies, other quantities are important in determining the properties of the nucleus. Such an example is represented by the quadrupole electromagnetic transitions, which are calculated with the following operator \cite{Wilets}:
\begin{equation}
T_{2,\mu}^{(E2)}=t\beta \Bigg\{D_{\mu,2}^{(2)}(\theta_{i})\cos\gamma+\frac{1}{\sqrt{2}}\left[D_{\mu,2}^{(2)}(\theta_{i})+D_{\mu,-2}^{(2)}(\theta_{i})\right]\sin\gamma\Bigg\},\,i=1,2,3.
\label{tranop}
\end{equation}
Here, $t=3R^{2}Ze\beta_{M}/4\pi$ is a scaling factor which depends on the nuclear radius $R=R_{0}A^{1/3}$, charge number $Z$, elementary charge $e$ and a scaling parameter $\beta_M$. Also, $R_{0}=1.2$ fm, while $A$ is the atomic mass.
Therefore, the quadrupole electromagnetic transitions are calculated using the transition operator (\ref{tranop}) and the wave function (\ref{wavet}):
\begin{eqnarray}
&&B(E2;\xi,n_{\gamma}LK\rightarrow\xi'n_{\gamma}'L'K')=\left(\frac{3R^{2}Ze}{4\pi}\right)^{2}\beta_{M}^{2}\times\nonumber\\
&&\left(B_{\xi,n_{\gamma}LK}^{\xi'n_{\gamma}'L'K'}G_{n_{\gamma}K}^{n_{\gamma}'K'}C_{KK'-KK'}^{L2L'}\right)^{2}.
\label{Etransitions}
\end{eqnarray}
where
\begin{equation}
B_{\xi n_{\gamma}LK}^{\xi'n_{\gamma}'L'K'}=\langle F_{\xi n_{\gamma}LK}(\beta)|\beta|F_{\xi' n_{\gamma}'L'K'}(\beta)\rangle,
\end{equation}
$C$ is the Clebsch-Gordan coefficient resulted from the matrix elements over the Euler angles, while $G$ takes the values $1$ for $\triangle K=0$, respectively $1/\sqrt{3q}$ for $|\triangle K=2|$ in the small angle approximation. Another important quantity, especially for identifying the presence of shape mixing, is the monopole transition $E0$ \cite{Wood2},
\begin{equation}
\rho^{2}(E0;0_{2}^{+}\rightarrow0_{1}^{+})=\left(\frac{3Z}{4\pi}\right)^{2}\beta_{M}^{4}[\langle F_{2000}(\beta)|\beta^{2}|F_{1000}(\beta)\rangle]^{2},
\label{monopole}
\end{equation}
In the present study, the above quantities are analyzed also in relation to the probability density distribution of deformation in $\beta$:
\begin{equation}
P\rho_{\xi L}(\beta)=[F_{\xi L}(\beta)]^{2}\beta^{4},\;n_{\gamma}=K=0,
\label{density}
\end{equation}
and to the effective octic potential
\begin{equation}
V_{eff}(\beta,L)=\frac{L(L+1)/3+2}{\beta^{2}}+\beta^{2}+b_{1}\beta^{4}+b_{2}\beta^{6}+b_{3}\beta^{8}.
\label{effpot}
\end{equation}
All these correlations are done for a better understanding of the structure of the lowest collective quadrupole states in relation to the presence of different phenomena such as shape phase transition, shape coexistence and shape mixing.

\section{Numerical results and applications}
The shape evolution of the lowest quadrupole collective states of the $^{94-104}$Zr even-even isotopes is investigated with the Bohr-Mottelson Hamiltonian with octic potential and axial deformation (BMH-OP) introduced in Section 2. The model parameters, fitted as a function of the experimental data \cite{Marchini,Zielinska,Abriola1,Abriola2,Chen,Singh1,Frenne,Urban,Blachot} of these isotopes, are given and explained in Table \ref{tab1}. 
\begin{table}[h]
\caption{The free parameters of the BMH-OP are fitted for experimental energies of the $^{94}$Zr \cite{Marchini,Zielinska,Abriola1}, $^{96}$Zr \cite{Zielinska,Abriola2}, $^{98}$Zr \cite{Chen}, $^{100}$Zr \cite{Singh1}, $^{102}$Zr \cite{Frenne,Urban}, $^{104}$Zr \cite{Blachot} isotopes. The scaling factors are determined such that the experimental energy of the $2_1^+$ state and the experimental $B(E2;2_1^+\rightarrow0_1^+)$ transition to be exactly reproduced, while $\beta_w$ is calculated based on the fitted parameters $b_{1}$, $b_{2}$ and $b_{3}$ from the constraint to intersect tangentially the tail of the octic potential. q is involved only for $^{102}$Zr, where experimental energies are available for the $\gamma$ band.}
\begin{center}
\resizebox{10.8cm}{1.6cm} {
\begin{tabular}{cccccccccc}
\hline
BMH-OP&\multicolumn{4}{c}{Free parameters}&&\multicolumn{2}{c}{Scaling factors}&&Calculated\\
\cline{2-5}\cline{7-8}\cline{10-10}
Isotope&$b_{1}$&$b_{2}$&$b_{3}$&$q$&&$\frac{\hbar^{2}}{2B}$ [keV]&$\beta_{M}$&&$\beta_{w}$\\
\cline{2-5}\cline{7-8}\cline{10-10}
$^{94}$Zr &$-$0.0416&0.00048&0&0&&991&0.050&&8.48\\
$^{96}$Zr &$-$0.0388&0&0.00001&0&&2360&0.079&&6.55\\
$^{98}$Zr &1.7082&$-$0.3366&0.01571&0&&741&0.092&&3.66\\
$^{100}$Zr&12.131&$-$4.7263&0.45219&0&&303&0.189&&2.87\\
$^{102}$Zr&16.953&$-$8.3814&1.00735&2.7&&227&0.220&&2.46\\
$^{104}$Zr&4.2622&$-$4.68947&0.86991&0&&170&0.285&&2.5\\
\hline
\end{tabular}}
\end{center}
\label{tab1}
\end{table}
It should be noted that the parameters of the $^{94,96}$Zr isotopes are taken from Refs. \cite{Buganu2,BudacaR}, where they were previously treated, while those corresponding to the $^{98,100,102,104}$Zr isotopes are obtained in the present work. The isotopes of Zr attracted a great interest in the last years from the scientific community due to the different phenomena manifested such as shape phase transition, shape coexistence, shape mixing and $B_{4/2}$ anomaly \cite{Buganu2,Marchini,Zielinska,Petrovici,Garcia,Togashi,Witt,Kumar,Gavrielov,BudacaR}. 
\begin{figure}
  \centering
 \includegraphics[width=0.5\textwidth]{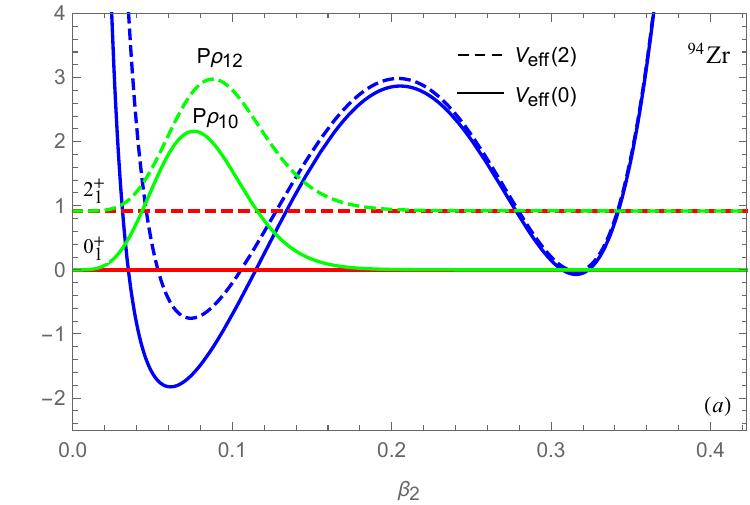}\includegraphics[width=0.5\textwidth]{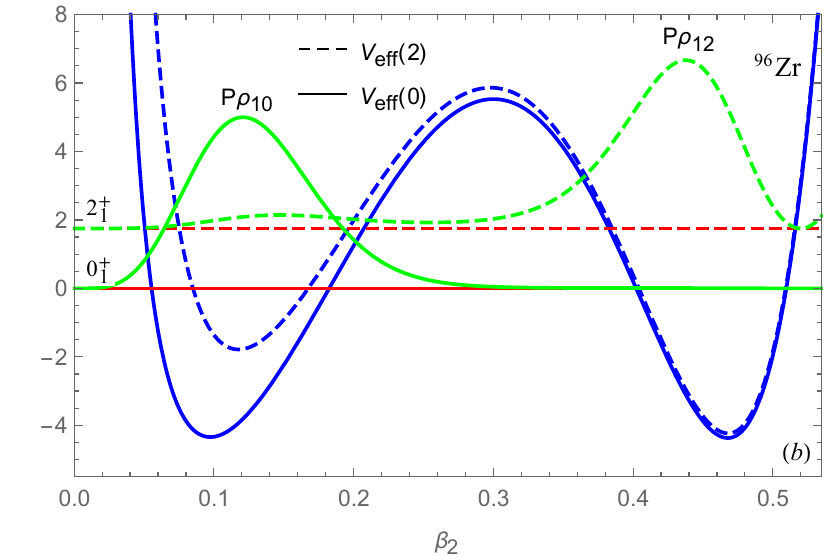}\\
 \includegraphics[width=0.5\textwidth]{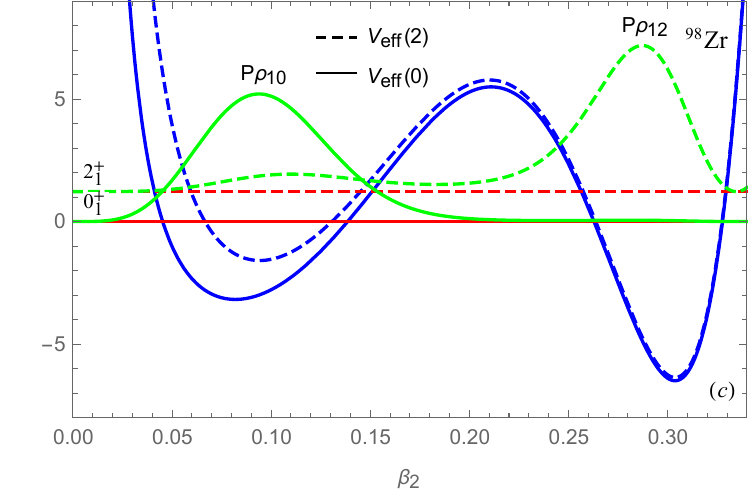}\includegraphics[width=0.5\textwidth]{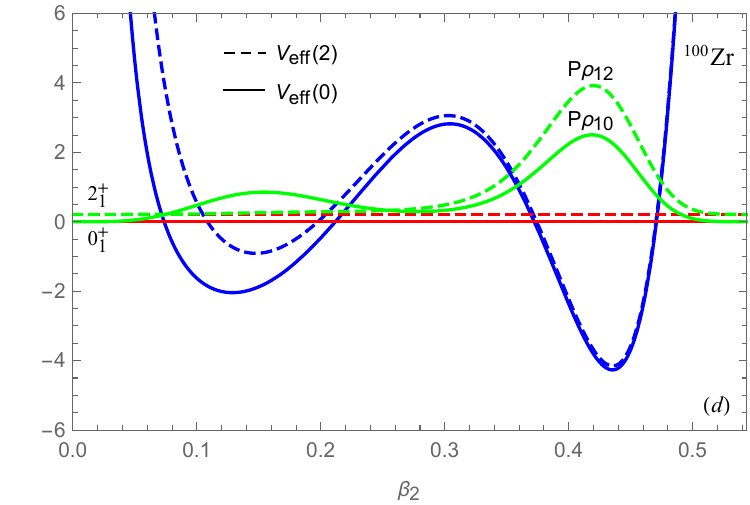}\\
 \includegraphics[width=0.5\textwidth]{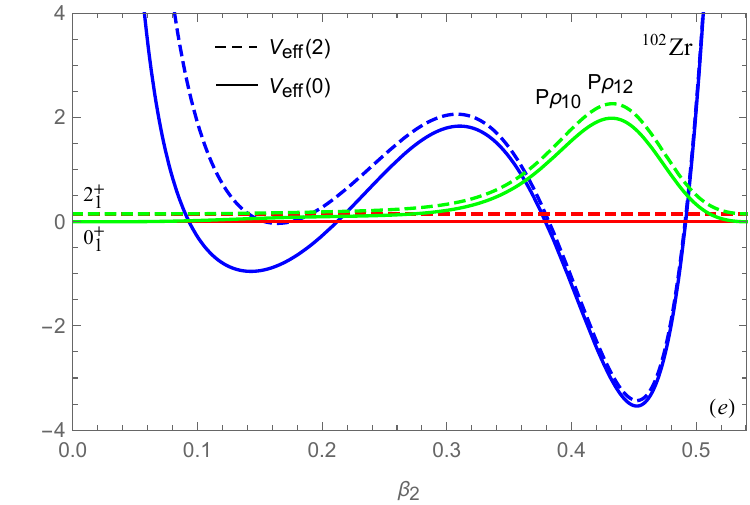}\includegraphics[width=0.5\textwidth]{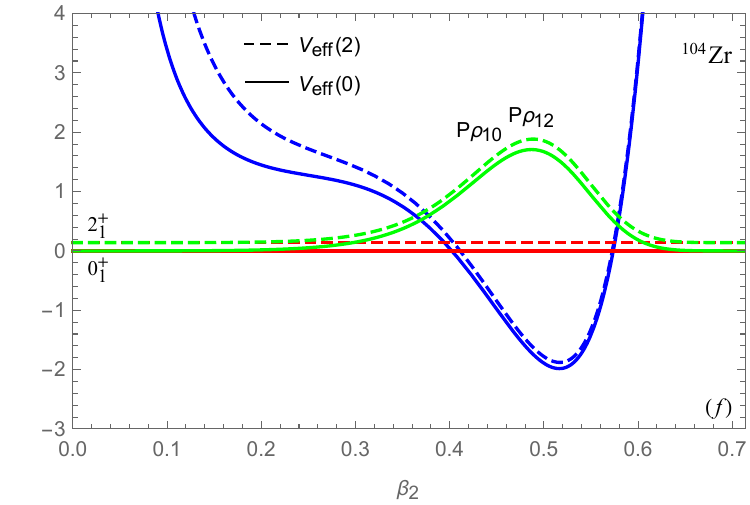}\\
  \caption{(Color online) Energy levels (\ref{energy}), effective potentials $V_{eff}(L)$ (\ref{effpot}) and probability density distribution of deformation $P\rho_{\xi L}$ (\ref{density}) for the $0_1^+$ and $2_1^+$ states are represented in panels $(a)-(f)$ for the $^{94-104}$Zr isotopes. The energies and the effective potentials are given in keV units.}
   \label{fig1}
\end{figure}
\begin{figure}
  \centering
 \includegraphics[width=0.5\textwidth]{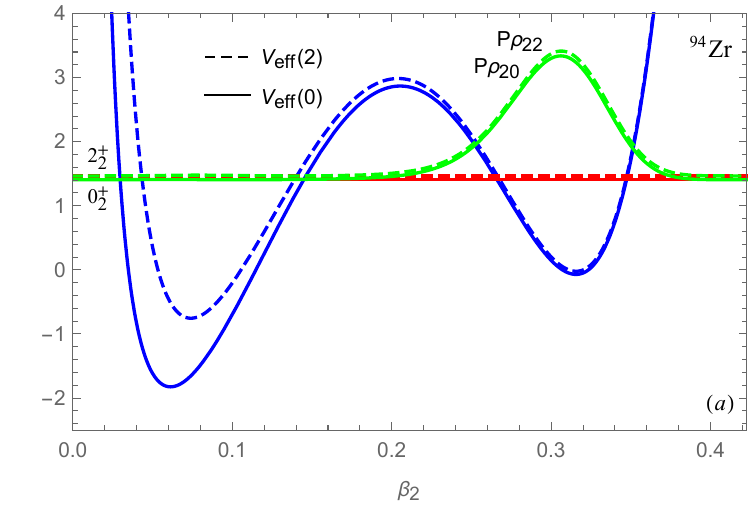}\includegraphics[width=0.5\textwidth]{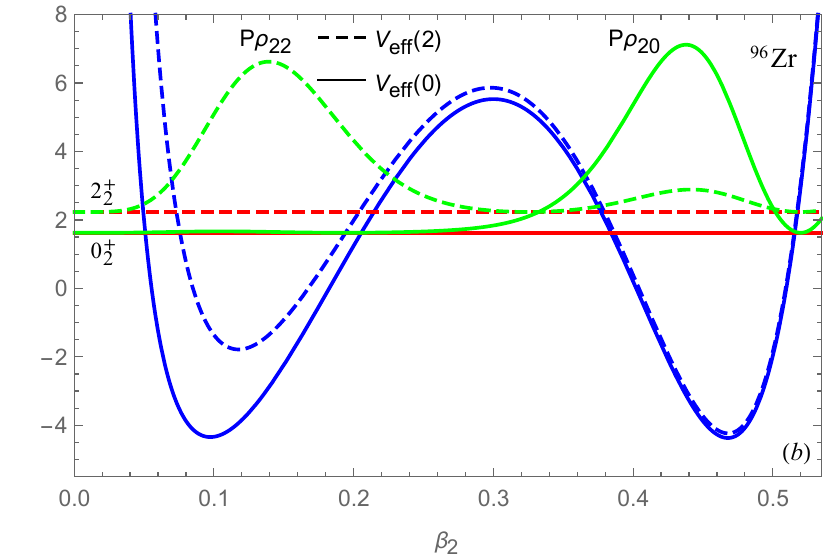}\\
 \includegraphics[width=0.5\textwidth]{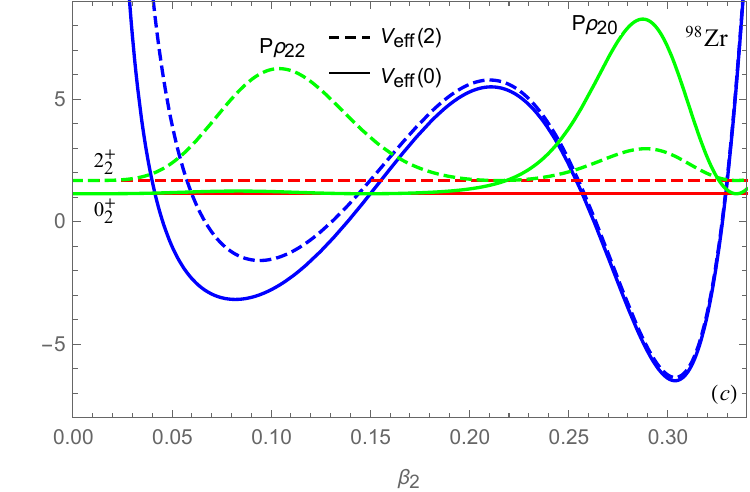}\includegraphics[width=0.5\textwidth]{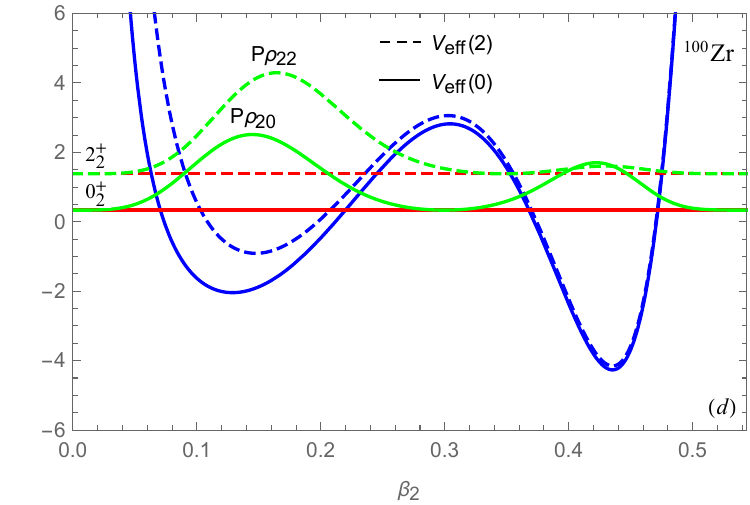}\\
 \includegraphics[width=0.5\textwidth]{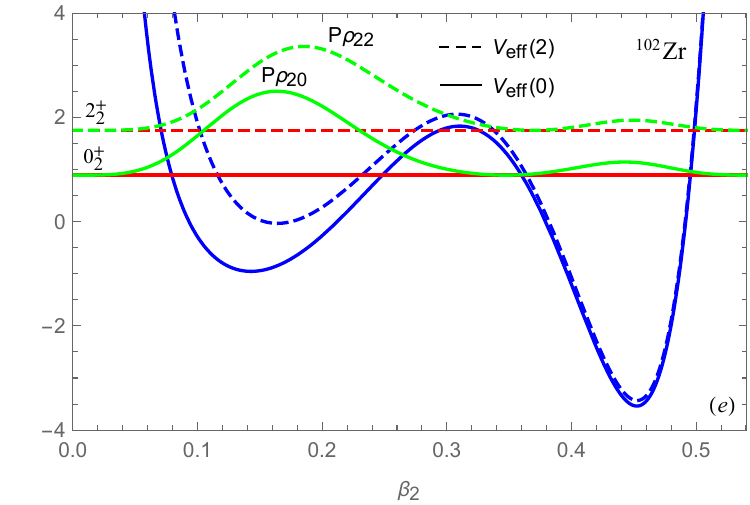}\includegraphics[width=0.5\textwidth]{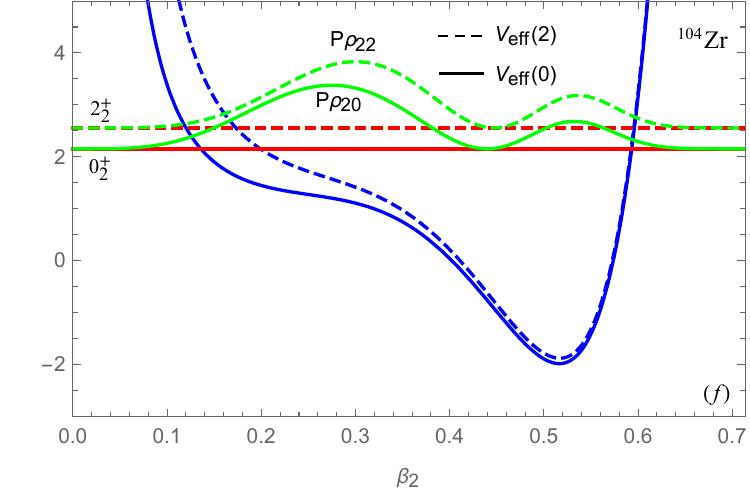}\\
  \caption{(Color online) Energy levels (\ref{energy}), effective potentials $V_{eff}(L)$ (\ref{effpot}) and probability density distribution of deformation $P\rho_{\xi L}$ (\ref{density}) for the $0_2^+$ and $2_2^+$ states are represented in panels $(a)-(f)$ for the $^{94-104}$Zr isotopes. The energies and the effective potentials are given in keV units. }
   \label{fig2}
\end{figure}
A special attention is given here to the sudden change in shape near $A=100$, reported in previous studies \cite{Garcia,Togashi,Kumar,Gavrielov}, but also to the structure of the states of the $^{98-104}$Zr isotopes in relation to the presence of the shape coexistence and mixing.
Therefore, not only the ground-state shape phase transition is followed, but also the change in shape along the chain for the excited states.
For that purpose, in Figs. \ref{fig1} and \ref{fig2} are plotted the effective potential (\ref{effpot}), the absolute energy (\ref{energy}) and the probability density distribution of deformation (\ref{density}) for the $0_1^+$ and $2_1^+$ states, respectively for the $0_2^+$ and $2_2^+$ states for each of the considered isotopes. First of all, it is worth noting that the effective potential has two minima for all isotopes corresponding to the approximately spherical and axially-symmetric shapes. In the case of $^{94}$Zr, the spherical minimum is lower in energy than the deformed one, which are in favor of a spherical shape for the $0_1^+$ and $2_1^+$ states. Instead, the two minima are almost degenerated for $^{96}$Zr allowing to the $2_1^+$ state, whose energy is the highest in this case according to Fig. \ref{fig3}, to overcome the barrier of the potential and become axially-symmetric deformed. This behavior of the two states explains why the $B(E2;2_1^+\rightarrow0_1^+)$ transition reaches a minim in $^{96}$Zr according to Fig. \ref{fig3}, namely, the two states are separated by a high barrier of the potential which reduces the strength of the $B(E2)$ transition. A similar behavior is observed in $^{98}$Zr, where the deformed minimum is now lower in energy than the spherical one. Even if up to now the ground state remained approximately spherical, its average $\beta_2$ deformation increased from $^{94}$Zr to $^{98}$Zr indicating a displacement of the ground state shape toward a deformed one of which change effectively starts from $^{100}$Zr where the probability density distribution of deformation for the $0_1^+$ state has two peaks. This latter situation corresponds to a mixing of the spherical and axially-symmetric shapes. Now, both $0_1^+$ and $2_1^+$ states have again the dominant peak above the same minimum, excepting that this time  it cooresponds to a  deformed shape, which leads to a rapid increase in the $B(E2;2_1^+\rightarrow0_1^+)$ transition. This increase continues to the $^{100,102}$Zr isotopes for which the shape transition from the spherical shape to the deformed one is completed for both states. Actually, the spherical minimum vanishes for $^{104}$Zr, the resulted potential corresponding only to a $\gamma$-stable axially-symmetric rotor. A similar behavior is observed in Fig. \ref{fig2} for the $0_2^+$ and $2_2^+$ states, being like in a mirror compared to the case of the $0_1^+$ and $2_1^+$ states. This evolution in shape of the $0_2^+$ and $2_2^+$ states can be also used to understand better the strength of the $B(E2)$s involving these states. This aspect will be further discussed in more detail in relation to the energy spectra shown in Figs. \ref{fig4}-\ref{fig7}. Since the structure of the states for the $^{94,96}$Zr isotopes have been already investigated within the present approach in \cite{Buganu2,BudacaR}, in the following the discussion is resumed only to the $^{98-104}$Zr isotopes. For a more detailed analysis of the obtained results in relation to the corresponding experimental data, each of these isotopes will be separately discussed in the next subsections.

\begin{figure}
  \centering
 \includegraphics[width=0.8\textwidth]{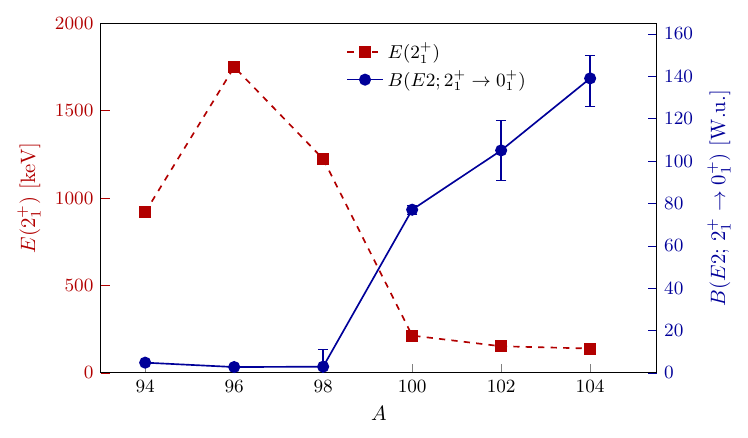}
  \caption{(Color online) The experimental energy of the $2_{1}^{+}$ state, given in keV, and the experimental $B(E2;2_{1}^{+}\rightarrow0_{1}^{+})$ transition, given in W.u., are plotted as a function of the mass number $A$ for the $^{94-104}$Zr isotopes.}
   \label{fig3}
\end{figure}

\subsection{Discussion for $^{98}$Zr}
\begin{figure}[h]
  \centering
 \includegraphics[width=0.8\textwidth]{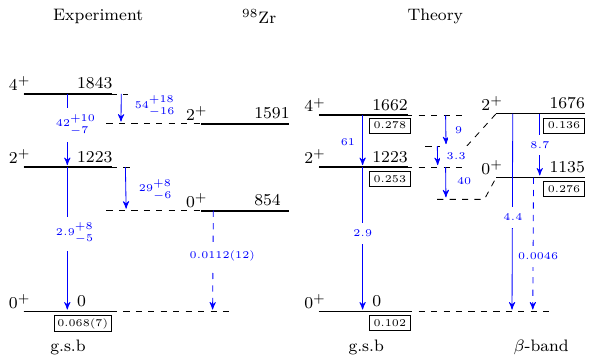}
 \caption{(Color online) Calculated energies (\ref{energy}), given in keV, as well as $B(E2)$ transitions in W.u (\ref{Etransitions}) and monopole $E0$ transition (\ref{monopole}) (dashed arrow) are compered to the corresponding experimental data of the $^{98}$Zr isotope \cite{Chen}. The average of the $\beta_2$ deformation is given in rectangle frame under each state and compared, only for the ground state $0_1^+$, to the value taken from the database https://www.nndc.bnl.gov/nudat3/.}
   \label{fig4}
\end{figure}

The experimental data for $^{98}$Zr are taken from Ref. \cite{Chen}, where the $4^+$ state at 2048 keV is attributed to the ground band instead of the lower $4^+$ state at 1843 keV. Within the present model, the latter state accommodates better the ground band according to the root mean square value of the fit. This consideration is supported also by the results shown in Fig. \ref{fig4}, where the experimental contraction in energy between the $4_1^+$ and $2_1^+$ states is well reproduced in theory. 
Moreover, a large value of the $B(E2;4_1^+\rightarrow2_1^+)$ transition of $42_{-7}^{+10}$ W.u., compared to the value of $2.9_{-5}^{+8}$ W.u. for the $B(E2;2_1^+\rightarrow0_1^+)$ transition, is also seen by theory at 61 W.u.. Instead, a smaller value is calculated for the $B(E2;4_1^+\rightarrow2_2^+)$ transition, which is measured with large errors, while for the $B(E2;2_1^+\rightarrow0_2^+)$ transition is obtained a good agreement especially if the upper error is taken into account. For example, the experimental value would be 37 W.u, which is very close to the calculated one of 40 W.u.. This large strength of the $B(E2;2_1^+\rightarrow0_2^+)$ transition can be explained by the fact that both states are axially-symmetric deformed, having the peaks above the deformed minimum of the potential according to Figs. \ref{fig1} and \ref{fig2}. This conclusion can also be drawn from Fig. \ref{fig4}, by simply comparing the values of the average of the $\beta_2$ deformation given in rectangle frame under each energy level. The $\beta_2$ value is 0.253 and 0.276 for $2_1^+$ and $0_2^+$, respectively. Thus, the two states have similar $\beta_2$ deformations. Another important remark is that the $0_2^+$ state has a single peak instead of two as it is the case for one node of the wave function in this case. This aspect indicates that this state has a rotational behavior without a $\beta$-vibration component. This behavior of the $0_2^+$ state also contributes to the large value of the $B(E2;2_1^+\rightarrow0_2^+)$ transition, as well as to the very small value of the $\rho^{2}(E0;0_2^+\rightarrow0_1^+)$ monopole transition (dashed arrow) given by both experiment and theory. With other words, there is no mixing between the two states that would significantly contribute to this monopole transition. This can be seen from Figs. \ref{fig1}, \ref{fig2} and \ref{fig4}, where the $0_1^+$ state is approximately spherical $(\beta_2=0.102)$, while the $0_2^+$ state $(\beta_2=0.276)$ is axially-symmetric deformed. Therefore, there is no overlap between the two states. Additionally, two $B(E2)$s transitions are calculated for this isotope from the $2_2^+$ state to the $2_1^+$ and $0_1^+$ states  which can be taken as a reference for future experiments.

\subsection{Discussion for $^{100}$Zr}
\begin{figure}
  \centering
 \includegraphics[width=0.8\textwidth]{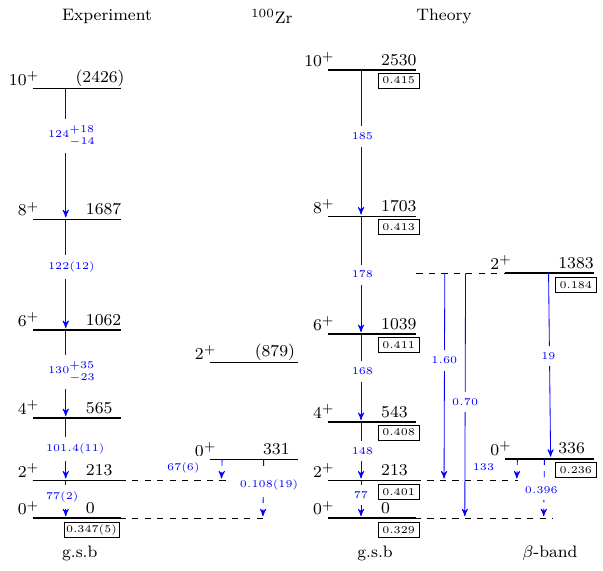}
  \caption{(Color online) Calculated energies (\ref{energy}), given in keV, as well as $B(E2)$ transitions in W.u (\ref{Etransitions}) and monopole $E0$ transition (\ref{monopole}) (dashed arrow) are compered to the corresponding experimental data of the $^{98}$Zr isotope \cite{Singh1}. The average of the $\beta_2$ deformation is given in rectangle frame under each state and compared, only for the ground state $0_1^+$, to the value taken from the database https://www.nndc.bnl.gov/nudat3/. }
   \label{fig5}
\end{figure}

\begin{figure}
  \centering
 \includegraphics[width=1.0\textwidth]{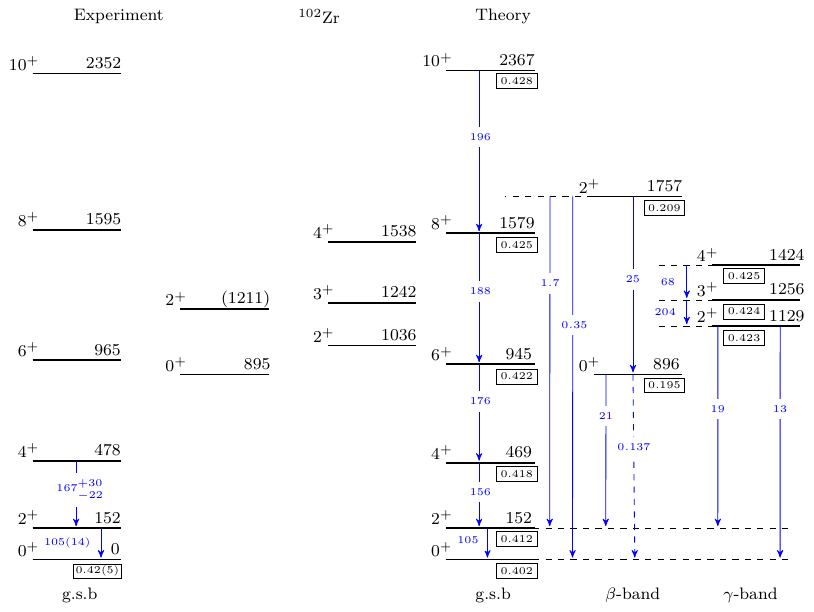}
  \caption{(Color online) Calculated energies (\ref{energy}), given in keV, as well as $B(E2)$ transitions in W.u (\ref{Etransitions}) and monopole $E0$ transition (\ref{monopole}) (dashed arrow) are compered to the corresponding experimental data of the $^{98}$Zr isotope \cite{Frenne,Urban}. The average of the $\beta_2$ deformation is given in rectangle frame under each state and compared, only for the ground state $0_1^+$, to the value taken from the database https://www.nndc.bnl.gov/nudat3/. }
   \label{fig6}
\end{figure}

\begin{figure}[h]
  \centering
 \includegraphics[width=0.6\textwidth]{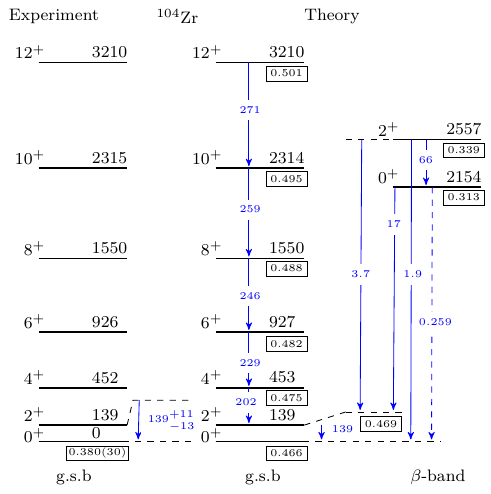}
  \caption{(Color online) Calculated energies (\ref{energy}), given in keV, as well as $B(E2)$ transitions in W.u (\ref{Etransitions}) and monopole $E0$ transition (\ref{monopole}) (dashed arrow) are compered to the corresponding experimental data of the $^{98}$Zr isotope \cite{Blachot}. The average of the $\beta_2$ deformation is given in rectangle frame under each state and compared, only for the ground state $0_1^+$, to the value taken from the database https://www.nndc.bnl.gov/nudat3/. }
   \label{fig7}
\end{figure}

According to Fig. \ref{fig1}, $^{100}$Zr is the isotope associated to the critical point of the shape phase transition.
Indeed, the $0_1^+$ state presents a mixing of the spherical and deformed shapes indicating that this is the point where the shape changes. A shape mixing is found also for the $0_2^+$ state, which explains the very large $\rho^{2}(E0)$ monopole transition observed between these two states. The same mixing is responsible for the large strength of the $B(E2;0_2^+\rightarrow2_1^+)$ transition. Concerning the energies of the considered states, shown in Fig. \ref{fig5}, these are well reproduced by the present model. 
An exception is represented by the energy of the $2_2^+$ state, as well as of the $10_1^+$ state, the two states being not included in the fit. This is the reason for which these states appear in parentheses. The model keeps the step with the values of the $B(E2)$s in the ground band up to $6^+$ inclusive, while for the highest states a divergence shows up. An interesting remark is that the calculated value of the $B(E2;2_2^+\rightarrow0_2^+)$ transition of 19 W.u. is very small compared to the measured values of the $B(E2)$ transitions from the ground band. If this value is confirmed by experiment, then a possible interpretation would be that, according to Fig. \ref{fig2} (d), the $2_2^+$ state has a single peak above the first minimum of the potential, while the $0_2^+$ state is not completely above this minimum having also a smaller peak above the deformed minimum. In this case, the overlap of the two states decreases reducing in this way the strength of this $B(E2)$ transition. As in the case of $^{98}$Zr, other two $B(E2)$s are calculated from the $2_2^+$ state to the $2_1^+$ and $0_1^+$ states. The strength of these $B(E2)$ transitions are smaller compared to the case of $^{98}$Zr, the states involved in transition being this time more separated by the barrier of the potential.

\subsection{Discussion for $^{102}$Zr}
Most of the experimental electromagnetic transitions for this isotope are not yet measured for the considered states, but instead one has energies for three states of the $\gamma$ band. There is an overall good agreement between theory and experiment regarding the energies, excepting again the energy of the $2_2^+$ state which is not included in the fit. The $B(E2;4_1^+\rightarrow2_1^+)$ transition of $167_{-22}^{+30}$ W.u. is calculated at 156 W.u., which falls within the given range of errors. Many other $B(E2)$s are calculated as a reference for future experiments. One can observe that the theoretical value of the $\rho^{2}(E0)$ transition decreases compared to $^{100}$Zr. The mixing is reducing while the critical point is crossed. Concerning the $\beta_2$ deformation of the $\gamma$ band states, this remains almost constant in band being very close to the values of the states of the ground band. A consistent difference in deformation is observed compared to the $0_2^+$ and $2_2^+$ states, which are positioned more above the first minimum of the potential. In conclusion, the $\gamma$-band does not present shape coexistence and mixing relative to the ground band.

\subsection{Discussion for $^{104}$Zr}
The available experimental energies of the ground band for $^{104}$Zr are almost exactly reproduced within the present model. The result is related of course with the missing of the shape coexistence and mixing phenomena, which reduces the complexity of the structure of the states. This pattern of the rotational states of the ground band corresponds to a $\gamma$-stable axially-symmetric rotor, assumption which is supported by the plots from Fig. \ref{fig1} (f) and Fig. \ref{fig2} (f). The effective potential for $^{104}$Zr presents a single well-deformed minimum instead of two as in the previous cases, the $0_1^+$ and $2_1^+$ states have a single peak around this minimum associated with pure rotations, while the $0_2^+$ and $2_2^+$ states have a pattern of a $\beta$-vibration motion with the two peaks corresponding this time to one node of the wave function. Therefore, one can say that the $^{104}$Zr closes the shape phase transition.

\subsection{Discussion in relation to previous results}

The evolution of the ground state deformation described within the BMH-OP approach is in good agreement with that found involving the Interacting Boson Model with Configuration Mixing approach (IBM-CM) \cite{Garcia,Gavrielov,Duval}. Within the IBM-CM approach, the phase transition takes place from $^{98}$Zr, of which ground state still preserves a spherical shape as in the case of $^{94,96}$Zr \cite{Buganu2,Marchini,Zielinska,Petrovici,BudacaR}, to $^{100}$Zr for which coexisting spherical and prolate minima are present, continuing then to $^{102-110}$Zr where the prolate shape stabilizes.  Within the BMH-OP approach, the effective potential has two minima for all $^{94-102}$Zr isotopes reflecting the presence of the shape coexistence or mixing, while the probability density distribution of deformation shows further the change in shape for each state. For example, according to Figs. \ref{fig1} and \ref{fig2}, in $^{94}$Zr, the $0_1^+$ and $2_1^+$ states have an approximately spherical shape, while the $0_2^+$ and $2_2^+$ states are clearly deformed. The shape of these states evolves in opposite direction along the chain reaching the critical point for $^{100}$Zr where the $0_1^+$ and $0_2^+$ states  are mixed, both with two peaks in the density of deformation, while for $^{102}$Zr the situation is reversed compared to the beginning of the shape phase transition. The $0_2^+$ and $2_2^+$ states for $^{102}$Zr are less-deformed, while the $0_1^+$ and $2_1^+$ states are now above the well-deformed minimum. Basically, one can observe an exchange of shapes between the $0_1^+$, $2_1^+$ states and the $0_2^+$, $2_2^+$ states which affect both the level structure and the electromagnetic transitions of these isotopes. Such an example has been previously discussed regarding the evolution of the $B(E2;2_1^+\rightarrow0_1^+)$ transition in relation to the energy of the $2_1^+$ state along the isotopic chain. In Ref. \cite{Buganu2}, for $^{94}$Zr, it is shown that this trend of shape exchange between states is valid also for the $4_1^+$ and $4_2^+$ states. The $4_1^+$ is axially-symmetric deformed, while the $2_1^+$ state is approximately spherical explaining the so-called $B_{4/2}$ anomaly, while in turn the approximately spherical shape of the $4_{2}^+$ state reproduces well the large $B(E2;4_2^+\rightarrow2_1^+)$ transition observed experimentally. The change in shape of the ground state, as well as for the lowest-excited states have been also investigated with the Monte Carlo Shell Model MCSM \cite{Togashi,Otsuka} with small differences compared to the present study. For example, the $^{100}$Zr isotope is identified as the critical point, but its ground state being only prolate deformed compared to a shape mixing in the present study. Concerning the $2_1^+$ state, it remains spherical within MCSM for $A=92-96$ and then it changes to prolate for $A\geq98$. In the present model, the $2_1^+$ state is prolate deformed with a very small spherical component starting with $A=96$ and becomes strictly deformed from $A=100$. A correlation between the change in deformation and evolution of the $B(E2;2_1^+\rightarrow0_1^+)$ transition is also underlined in \cite{Togashi}, while the study is extended to other excited states involving also oblate and triaxial deformatio

\section{Conclusions}
The Bohr-Mottelson Hamiltonian with octic potential and axially-symmetric deformation has been applied to follow the change in shape for the lowest collective states within the $^{94-104}$Zr isotopic chain, but also to investigate the structure of the states for the $^{98-104}$Zr isotopes which were not treated before within the present approach.
A ground-state phase transition (SPT) has been found taking place from an approximately spherical shape for $^{94,96,98}$Zr, crossing a critical point in $^{100}$Zr where a mixing of an approximately spherical and axially-symmetric shapes is found, respectively continuing to $^{102,104}$Zr for which the ground state becomes axially-symmetric deformed. This SPT is investigated in relation to the evolution of the effective potential and in correlation to the probability density distribution of deformation. The method offers a better view of the SPT compared to the situation in which the analysis is resumed only to the change of the potential. For example, the two minima of the potential determined for $^{94-102}$Zr reflects more the presence of the shape coexistence or mixing for these isotopes, while the plot of the probability density distribution of the state with respect to the form of the potential give us the shape of the state.
The change in shape has been also investigated for the lowest excited states evidencing that the overall transition in shape starts earlier, even from $^{96}$Zr. The $2_1^+$ state becomes axially-symmetric deformed, while the $2_2^+$ approximately spherical, both states presenting a small mixing of the shape had in $^{94}$Zr. This abrupt change is correlated in the present study with the minimum in the $B(E2;2_1^+\rightarrow0_1^+)$ transition, respectively the maximum of the $2_1^+$ energy observed in experiment in $^{96}$Zr. There is a clear correspondence here between the difference in the $\beta_2$ deformation of the $0_1^+$ and $2_1^+$ states and the reduce in strength of the $B(E2;2_1^+\rightarrow0_1^+)$ transition, as well as between the increase of this $B(E2)$ with $A$ and with the displacement of the $0_1^+$ state toward the deformed minimum where the $2_1^+$ state already is. Another interesting remark is that the $0_1^+$ and $2_1^+$ states exchange their approximately spherical shape with the axially-symmetric deformation of the $0_2^+$ and $2_2^+$ states manifesting different degrees of shape coexistence and mixing along this transition, especially in the vicinity of the critical point.
The structure of the states for the $^{98,100,102}$Zr is better understood through the coexistence and mixing phenomena. Instead, the $^{104}$Zr isotope fits very well the description corresponding to the $\gamma$-stable axially-symmetric rotor.
The present results are discussed in relation with those obtained involving the Interacting Boson Model with Configuration Mixing approach and the Monte Carlo Shell Model finding an overall agreement.

\section*{Acknowledgments}
This work was supported by grants of the Ministry of Research, Innovation and Digitalization, through the project number PN-23-21-01-01/2023.

\end{document}